%% file: main.tex
\PassOptionsToClass{cameraready}{Interspeech27}
\AddToHook{class/Interspeech27/after}{%
  \author{Yuanzhong}{Zheng}
  \author{An}{Zhu}
  \author{Mingjie}{Chen}
  \author{Youhai}{Jiang}
  \address{VoxNexus, Singapore}
  \email{}
}
\documentclass{Interspeech27}

\title{Better Selection, Worse Recognition? Joint Relative and Absolute Supervision for N-Best ASR Distillation}

\begin{document}
\maketitle

\begin{abstract}
A transducer can select the correct transcript from an N-best list yet omit most of it in free decoding. On 1,299 diagnostic utterances, listwise Kullback--Leibler (KL) distillation improved selection but raised free-decoding character error rate from 6.16\% to 8.60\%. Two KL models trained with different seeds produced distinct short outputs on 25 shared failures. Each preferred the other's output to the target chosen by fusing teacher and generator scores. A target likelihood loss reversed these preferences. In two runs on five sets, we counted 1,995 severe deletion events with our KL baseline, 23 with the target loss alone, and 16 with both. With severe cases excluded, retaining KL reduced errors on every set in both runs. For a second student, the list oracle beat ASR-only decoding overall but fell short on 58 of 259 meeting utterances. Those 58 accounted for 99 of the 114 net additional errors under joint training. We recommend checking list coverage per utterance in each domain.
\end{abstract}

\section{Introduction}
On an utterance from AISHELL-1, a transducer ranked the correct transcript first among 15 candidates. The 16 Chinese characters meant ``through organizational mobilization, policy guidance, and other channels.'' Asked to transcribe the same speech freely, it returned only ``\emph{tongguo} \ldots\ \emph{tujing}'' (``through \ldots\ channels''). In place of the twelve missing characters, it emitted 119 consecutive blanks over 4.76 seconds (Fig.~\ref{fig:diagnosis}b).

A large speech recognizer can teach a compact transducer by comparing possible transcripts of the same speech. In N-best knowledge distillation (KD), the teacher can score candidate transcripts even when the two models use different vocabularies \cite{hsu2020local,shivakumar2023distillation,zeineldeen2023fsnorm}. The student learns to distribute probability among the candidates. At inference it can produce a transcript that never entered that competition.

Did beam search miss the full sentence, or did the model actually prefer the shorter one? We compare the same two transcripts under different models, summing over all alignments. We then ask whether a student trained with a different seed also prefers the first student's mistake.

We pair listwise ranking with a likelihood loss on the transcript chosen by fusing teacher and generator scores. We test whether this loss prevents deletions and whether keeping the ranking term still helps once deletions are rare. A second student shows how this supervision can reinforce omissions already present in the list.

\input{fig1.tex}

\section{What the list leaves unconstrained}
\label{sec:method}
\noindent\textbf{Relative supervision.} A frozen transducer distilled from connectionist temporal classification (CTC) posteriors generated the main student's lists $H(x)$ with up to 16 distinct token sequences each (modified beam search, beam 16, blank penalty $b=0.6$).

For each $y_i\in H(x)$, $L_i$ counts SentencePiece tokens plus two initial decoder context positions. Dividing the generator's log score by $L_i$ gives $n_i$. The teacher uses its own tokens, including an end-of-sequence marker (EOS), giving $t_i=\log P_{\mathrm{teacher}}(y_i,\mathrm{EOS}\mid x)/(|y_i|_{\mathrm{teacher}}+1)$. The student uses $s_i(\theta)=\ell_i/L_i\le 0$, where $\ell_i$ is the modified-transducer log score at pruning width five \cite{kuang2022pruned}. We subtract $b=0.6$ from the main student's blank logit before log-softmax. We tuned fusion on 2,304 development utterances and froze lists and targets. At unit temperature \cite{hsu2020local,shivakumar2023distillation},
\begin{equation}
q_i=\operatorname{softmax}_i(0.75n_i+0.25t_i),\quad
p_i=\operatorname{softmax}_i(s_i).
\end{equation}
Let $i^\star=\arg\max_i q_i$. Fusion selects $y_q=y_{i^\star}$, the student maximizes $s_i$ on the list, and free decoding can leave the list.

\noindent\textbf{How can a transcript rise in rank and lose probability?} A common shift in all $s_i$ leaves the Kullback--Leibler (KL) divergence $\mathrm{KL}(q\Vert p_\theta)$ unchanged. The target can lose likelihood yet gain share if rival scores fall further. This resembles likelihood displacement in preference learning \cite{razin2025unintentional}.

To see when competitors must lose ground, hold rival scores at initialization $s_j^0=s_j(\theta_0)$. Since $s_\star=s_{i^\star}(\theta)\le 0$, the target's share is bounded by
\begin{equation}
  p_{i^\star} \le U_\star =
  \left(1 + \sum_{j\ne i^\star}\exp s_j^0\right)^{-1}.
  \label{eq:ceiling}
\end{equation}
If $q_{i^\star}>U_\star$, matching it requires lowering the sum of exponentiated rival scores. The bound does not predict how $s_\star$ changes. Shared encoder states and prefixes allow it to fall with its rivals.

Each blank advances time without emitting a token. A run of high-probability blanks can thus skip words at little cost (Fig.~\ref{fig:diagnosis}b). KL never compares $y_q$ with a shortened transcript outside the list.

\noindent\textbf{Absolute supervision.} The full-batch automatic speech recognition (ASR) loss uses the original labels on augmented audio. It need not preserve the score of $y_q$ on clean audio. For utterances with lists ($\mathcal B_{\mathrm{KD}}\subseteq\mathcal B$), we reward that score directly.
\begin{equation}
  \mathcal L_{\mathcal B} = \mathcal L_{\mathrm{ASR}}(\mathcal B)
  + \lambda \sum_{x \in \mathcal B_{\mathrm{KD}}} \mathcal L_{\mathrm{aux}}(x),
\end{equation}
\begin{equation}
  \mathcal L_{\mathrm{aux}} = \mathrm{KL}(q\Vert p_\theta) - \gamma s_\star .
  \label{eq:joint}
\end{equation}
The KL derivatives with respect to the list scores sum to zero, $\sum_i(p_i-q_i)=0$. Adding the Top-1 negative log-likelihood (NLL) term changes this sum to $-\gamma$. It reuses $s_\star$ from the KL computation, requires no extra forward pass, and leaves decoding unchanged.

\section{Experimental setup}
\label{sec:setup}
\noindent\textbf{Models and data.} We continued training a 72M-parameter non-causal Zipformer \cite{yao2024zipformer} already adapted with pseudo-labels from several recognizers. All models used the same mix of human transcripts, weak labels, and existing pseudo-labels for ASR. ASR-only continuation (No KD) used these labels alone. Our teacher, Qwen3-ASR-1.7B \cite{shi2026qwen3asr}, scored the lists. For teacher 1-best pseudo-labeling, we trained on the teacher's own decoded transcript using unnormalized pruned NLL at $b=0$.

Each epoch sampled about 959 hours. All examples received ASR supervision on MUSAN-augmented audio. We combined the pruned transducer loss with CTC and consistency-regularized CTC, each weighted at 0.2 \cite{kuang2022pruned,yao2025crctc}. For list distillation, utterances from a 489-hour pool also received supervision on clean audio. With repeated sampling, they accounted for about 56\% of each epoch by duration. English replay received ASR supervision only.

We trained for four epochs (1,800 scheduled batches) with ScaledAdam (base learning rate 0.002) and a 100-update auxiliary ramp-up. We evaluated final checkpoints in two paired runs (S1 and S2).

\noindent\textbf{Loss weights.} We measured root-mean-square encoder gradients on 12 fixed batches at initialization. The labels 30\% KL and 60\% KL give the target ratio of the weighted KL gradient magnitude to the ASR gradient magnitude. For 30\% KL this gave $\lambda=205.21$.

We calibrated teacher 1-best, Normalized NLL, and Anchored KL separately to 30\%. Normalized NLL rewards each candidate in proportion to its weight in $q$ via $-\sum_i q_i s_i$. Anchored KL adds $[\max(0,s_\star^0-s_\star)]^2$ to KL. The penalty vanishes once the target score reaches its cached initial value. Top-1 NLL continues to reward increases above that value.

For Anchored KL and KL + Top-1 NLL, we matched batch order within each run and fixed $\lambda$ at 137.06, the value calibrated for Anchored KL. We chose $\gamma$ from $\{0.1,0.3,1\}$ in S1. The lowest mean character error rate (CER) on AISHELL-1 dev, WenetSpeech dev, and AliMeeting near eval came at $\gamma=1$, which we kept for S2. When removing KL, we held the Top-1 NLL coefficient $\lambda\gamma=137.06$ fixed.

\noindent\textbf{Evaluation.} Core-5 comprises 60,830 utterances from AISHELL-1 \cite{bu2017aishell}, ChildMandarin \cite{zhou2025childmandarin}, WenetSpeech Meeting and Net \cite{zhang2022wenetspeech}, and AliMeeting near test \cite{yu2022m2met}. Adding far-field AISHELL-4 \cite{fu2021aishell4}, THCHS-30 \cite{wang2015thchs30}, and code-switched ASCEND \cite{lovenia2022ascend} yields 75,170 utterances (All-8). We report AISHELL-4 separately for far-field meetings; the pool included 2.8 hours of its training split and no test audio.

We sampled 1,299 diagnostic utterances from held-out test splits, cycling through parent recordings. We oversampled sources where KL had raised CER in both prior runs. AISHELL-1 and WenetSpeech Net supplied 1,040 utterances, and WenetSpeech Meeting and AliMeeting near supplied the remaining 259.

We decoded the main student with FP32 Sherpa-ONNX modified beam search (beam 4, $b=0.6$), counting Chinese characters and normalized English words. On the diagnostic sample, we pooled errors over 25,600 reference units per run for both in-list selection and free decoding. Core-5 and All-8 give equal weight to each test set and run.

We counted a severe deletion event when an utterance incurred at least five more deletions than under No KD in the same run. We report differences in percentage points (pp) with paired 95\% confidence intervals (CIs) from 10,000 bootstrap draws \cite{liu2020blockwise}. We resampled speaker or recording groups within sets and individual utterances on ASCEND, with runs fixed.

\section{Results}
\subsection{Which transcript does the student prefer?}
\label{sec:offpool}
On the diagnostic sample, 30\% KL improved the student's selection from the list. Relative to No KD, candidate CER fell from 6.18\% to 6.05\% ($-0.123$~pp, 95\% CI $-0.241$ to $-0.008$). When the student decoded the same audio freely, CER rose from 6.16\% to 8.60\% (Fig.~\ref{fig:diagnosis}a).

The two KL runs shared 44 severe deletion cases. In batched PyTorch beam-4 decoding, each output had fewer tokens than any candidate. Both models selected an error-free candidate on 19 of the 44, including the opening example.

The aggregate gain in selection came from the other 1,255 utterances. The repeated failures often preserved both ends of the sentence. Among the 40 cases per run with interior deletions, the longest interior blank span averaged 13.1 frames under No KD and 88.1 under KL.

The short outputs persisted with a wider beam. In single-utterance decoding ($b=0.6$), increasing the beam from 4 to 16 reduced the count of outputs shorter than every candidate from 41 to 39 of 44 per run.

To test the model's preference independently of beam search, we fixed two transcripts per utterance in each run. One was the shortened KL output and the other was the fused target $y_q$. We scored both under each model by summing over all alignments at $b=0$ without length normalization.

No KD preferred the short output in only one pair per run. After KL training, the short output won all 44 comparisons. The target's mean log probability fell from $-4.63$ to $-51.58$ nats, even as the shortened output gained probability (Fig.~\ref{fig:diagnosis}c).

\input{fig2.tex}

\noindent\textbf{Does the preference survive a change of seed?} So far, each KL model had scored its own output. We exchanged the shortened transcripts between runs while keeping $y_q$ fixed.

The two runs produced different normalized transcripts on 25 of the 44 utterances. In all 25 cases, each KL model preferred the other run's transcript to $y_q$. Under KL, the preference persisted even as the error changed. Both models trained with KL + Top-1 NLL preferred $y_q$ in every case.

\subsection{Can we keep the gains on other utterances?}
\label{sec:mask}
On Core-5, we marked the 1,072 utterances with severe deletions under 30\% KL in S1 and followed the same utterances in S2 (Fig.~\ref{fig:intervention}). Of these, 889 failed again. The full group contributed a 1.31~pp increase in S2 CER over No KD, outweighing a 0.29~pp reduction elsewhere.

With KL + Top-1 NLL, only two severe failures recurred in S2 within the fixed group of 1,072. The other 59,758 utterances contributed a 0.36~pp reduction in Core-5 CER. On the 44 transcript pairs in Fig.~\ref{fig:diagnosis}c, joint training reversed 43 preferences per run.

Length normalization moves rival scores closer to zero, tightening the bound in~(\ref{eq:ceiling}). At initialization, $q_{i^\star}$ exceeded this bound on 86.3\% of diagnostic utterances. With $q$ fixed, removing student length normalization reduced this fraction to 0.85\%.

In S1, lowering the KL weight to $\lambda=136.80$ still left 218 severe events, compared with ten for joint training at $\lambda=137.06$. We also tested two scoring changes with recalibrated weights and unchanged decoding. Removing student length normalization left six severe events. Removing the auxiliary blank penalty left five. Core-5 CER remained near the No KD baseline (7.04\% and 7.05\% vs.\ 7.02\%).

Supervising the target let us retain both scoring choices. Normalized NLL rewarded every candidate and left in-list CER near No KD (Fig.~\ref{fig:diagnosis}a). Like joint training, Anchored KL reversed 43 of 44 preferences per run. KL + Top-1 NLL needed no initial-score cache and achieved lower Core-5 CER (6.68\% vs.\ 6.79\%).

\input{table1.tex}

\subsection{If direct supervision works, why keep KL?}
\label{sec:mech}
We removed KL while holding the fused target and its NLL coefficient fixed. Top-1 NLL alone left just 23 severe events across both runs, close to the 16 with joint training (Table~\ref{tab:main}). Direct supervision thus accounted for most of the reduction in severe deletions.

Adding KL reduced CER on both full benchmarks. The paired changes were $-0.057$~pp on Core-5 (95\% CI $-0.081$ to $-0.032$) and $-0.046$~pp on All-8 (95\% CI $-0.072$ to $-0.019$). Fewer substitutions accounted for nearly half the Core-5 gain. On the 1,299 diagnostic utterances, the paired CIs for both in-list selection and free decoding included zero.

We then excluded every Core-5 utterance with a severe event under either objective in either run. On the remaining 60,807 utterances, adding KL still reduced CER on all five sets in both runs, by 0.063~pp on average.

\subsection{How does joint training compare in practice?}
\label{sec:boundary}
On AISHELL-1, the source of our opening example, CER rose from 2.59\% under No KD to 6.07\% with 30\% KL and fell to 2.38\% with joint training. Across runs, 30\% KL beat No KD on four of eight sets, including all three meeting sets.

\noindent\textbf{Teacher-generated transcripts.} Teacher 1-best nearly matched joint training on Core-5 but trailed it by 1.68~pp on far-field AISHELL-4. Substitutions accounted for about three quarters of the extra errors over No KD. With the fused target from the generator's list, Top-1 NLL alone closed most of that gap (Table~\ref{tab:main}).

\noindent\textbf{The role of the encoder.} We used linear weight interpolation \cite{wortsman2022wise,vander2023weight,lin2026speechft} to test which weights restored the preference for $y_q$. Development CER for 30\% KL favored a 25\% share of the initial weights. Mixing them into the full model reduced Core-5 CER from 8.13\% to 6.67\% and left ten severe events across both runs relative to the original No KD models.

Interpolating the encoder alone recovered 94.5\% of this CER reduction. On the 44 pairs per run in Fig.~\ref{fig:diagnosis}c, the short output won just once after encoder interpolation. Interpolating only the decoder and joiner left it ahead in all 44 pairs.

At the same 25\% mix, teacher 1-best reached 6.60\% on Core-5 and 60\% KL improved from 10.09\% to 8.07\% on All-8. Interpolating the joint model helped AISHELL-4 but hurt ChildMandarin, leaving All-8 at 8.11\%. For an existing KL checkpoint, interpolation can restore accuracy without retraining. Joint training lowered mean CER relative to No KD on all eight sets, reaching 8.10\% on All-8 without interpolation.

\input{table2.tex}

\subsection{What if the list lacks a good transcript?}
\label{sec:public}
In the opening example, the list contained the correct sentence but omitted a competing error. The reverse problem can arise during adaptation. As the student learns to recognize more words, a frozen generator may still omit them from every candidate.

We studied this setting with a public character-based Zipformer \cite{icefall2023publicstudent} in S1. Its frozen initialization generated the training lists with beam 16, using the same blank penalty ($b=1.2$) as beam-4 decoding. We calibrated each objective separately to 30\%. During ASR-only continuation, deletion rates on both full meeting sets fell from over 6\% to about 1.5\%.

Relative to No KD (7.83\%), Core-5 CER rose to 8.30\% with KL and 9.28\% with joint training ($\gamma=1$).

On the same 259 meeting utterances, we compared each student's lists with its own No KD output (Table~\ref{tab:coverage}). For the main student, choosing the best candidate per utterance could lower CER from 6.68\% to 3.98\%. Fusion captured part of this gain. For the public student, even this oracle barely improved on No KD.

Average oracle CER can hide gaps in list coverage. We first counted how often every candidate had more errors than No KD. This happened on just three utterances for the main student and 58 for the public student. Those 58 accounted for 99 of the 114 net additional errors under joint training on the public student's meeting sample.

On the remaining 201 meeting utterances, at least one candidate matched or beat No KD. Joint training added 28 errors where fusion missed such a candidate and saved 13 where it selected one.

Pooling domains would have made the public student's fused targets look promising across all 1,299 utterances (Table~\ref{tab:coverage}). Yet joint training saved only 20 errors outside meetings, leaving 94 additional errors overall.

We then examined the 385 severe deletion cases shared by three objectives across the public student's full Core-5 evaluation. The objectives were Top-1 NLL alone and joint training with $\gamma=1$ or $0.3$. Almost all of these utterances came from meetings.

We evaluated beam-16 lists from the same frozen initialization. On 357 of the 385 utterances, every candidate had more errors than the adapted No KD output.

We used exact scoring to compare $y_q$ with the 384 verified No KD transcripts. Standard KL shifted preference from the No KD transcript to $y_q$ on 67 utterances. All three Top-1 objectives produced this shift on the same 381 utterances. In 365 of those cases, $y_q$ contained more errors than the No KD output.

In both students, direct supervision changed which transcript won. In the opening example, it brought back the missing words. On these meeting recordings, the words were often missing from the target itself.

\section{Related work}
\label{sec:related}
Transducer distillation spans local prior matching \cite{hsu2020local}, soft and hard targets \cite{hwang2023soft}, discriminative rescoring \cite{shivakumar2023distillation}, and FS-Norm-Distill \cite{zeineldeen2023fsnorm}. In two-pass rescoring the final choice comes from the list. The best candidate sets an upper limit on what a selector can achieve. A student that decodes freely may recover words absent from every candidate or omit words they all share. This is why we compare its choices on and off the list on exactly the same audio.

Sequence training often combines a discriminative loss with a likelihood term \cite{guo2020mwer,lu2021hatmwer}. Our base transducer already receives a supervised loss. The added likelihood term evaluates the same target score used in the listwise comparison. Holding its weight fixed lets us measure the additional gain from matching the full distribution.

Work on likelihood displacement in preference learning includes DPO-Positive \cite{pal2024dpopositive} and Cal-DPO \cite{xiao2024caldpo}. In a transducer we can trace missing speech to a long blank span and test whether another model prefers the resulting error, even when it decoded a different transcript.

\section{Conclusion}
The student that returned four characters could already select all sixteen. Teaching it to favor the fused target restored the full transcript in that example and prevented most severe deletions on Core-5. Once those errors were rare, retaining listwise KL still improved recognition.

Before strengthening target supervision, check list coverage on labeled speech from each domain. Even a favorable average oracle CER can hide many utterances for which every candidate is worse than the adapted recognizer. Frequent gaps call for a better generator. When fusion overlooks good candidates, improve selection.

\clearpage
\section{Generative AI Use Disclosure}
The authors acknowledge the use of generative AI tools for minor language editing of the manuscript and for assisting with boilerplate code in data pre-processing and visualization scripts. No generative AI tools were used to generate scientific hypotheses, experimental results, or core analytical text. All code and text were verified by the authors, who assume full responsibility for the final work.

\bibliographystyle{IEEEtran}
\bibliography{references}
\end{document}

%% file: fig1.tex
\begin{figure*}[!t]
\centering
\includegraphics[width=\textwidth]{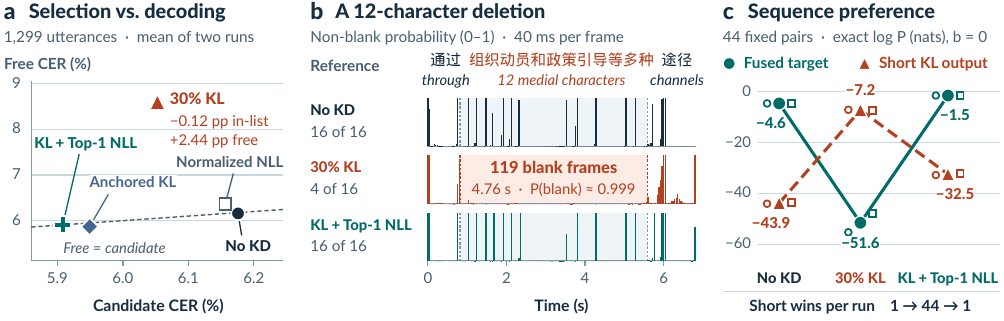}
\caption{A transcript can win on the list and lose in free decoding. (a)~Mean CER over two runs on 1,299 utterances. Changes use unrounded scores relative to No KD. (b)~In run 1, 119 blank frames separate \emph{tongguo} and \emph{tujing}. (c)~All models score the same 44 transcript pairs per run. Open circles and squares show runs 1 and 2. Filled symbols show means. On the 25 utterances with different errors, each KL model preferred the other run's short output every time. Neither joint model ever did.}
\label{fig:diagnosis}
\end{figure*}

%% file: fig2.tex
\begin{figure}[!t]
\centering
\includegraphics[width=\columnwidth]{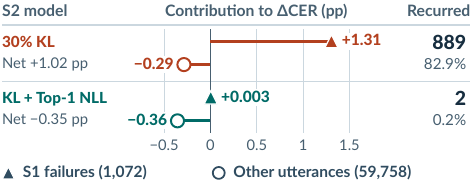}
\caption{How many of the 1,072 severe failures of 30\% KL in run 1 (S1) recurred in run 2 (S2)? Points show each group's contribution to S2 Core-5 CER relative to No KD. Net changes use unrounded values.}
\label{fig:intervention}
\end{figure}

%% file: table1.tex
\begin{table}[!t]
\centering
\caption{Free decoding before interpolation. CER (\%) is averaged over two runs. Events count severe deletions on Core-5 across both runs. Teacher 1-best uses the teacher's own transcript. The last two rows share the fused target and its NLL coefficient. A4 denotes AISHELL-4.}
\label{tab:main}
\small
\begin{tabular*}{\columnwidth}{@{\extracolsep{\fill}}lrrrr@{}}
\toprule
Objective & Events & Core-5 & A4 & All-8 \\
\midrule
No KD & --- & 7.02 & 15.46 & 8.49 \\
30\% KL & 1,995 & 8.13 & 15.09 & 9.49 \\
Teacher 1-best & 28 & 6.69 & 16.50 & 8.32 \\
\midrule
Top-1 NLL alone & 23 & 6.74 & 14.89 & 8.14 \\
KL + Top-1 NLL & \textbf{16} & \textbf{6.68} & \textbf{14.82} & \textbf{8.10} \\
\bottomrule
\end{tabular*}
\end{table}

%% file: table2.tex
\begin{table}[!t]
\centering
\caption{List coverage in S1. The first four measures are pooled CER (\%). Oracle selects the best candidate per utterance, Fusion selects $y_q$, and Joint decodes freely after KL + Top-1 NLL training ($\gamma=1$). All worse is the percentage of utterances on which every candidate has more errors than No KD. Bold values compare the same 259 meeting utterances.}
\label{tab:coverage}
\small
\setlength{\tabcolsep}{1.5pt}
\begin{tabular*}{\columnwidth}{@{\extracolsep{\fill}}lrrrrr@{}}
\toprule
Student and audio & No KD & Oracle & Fusion & Joint & All worse \\
\midrule
Main, meetings & 6.68 & 3.98 & 5.96 & 6.21 & \textbf{1.2} \\
Public, meetings & 7.56 & 7.34 & 10.47 & 10.13 & \textbf{22.4} \\
\midrule
Public, other (1,040) & 6.74 & 4.27 & 5.76 & 6.64 & 4.2 \\
Public, all (1,299) & 6.88 & 4.80 & 6.58 & 7.25 & 7.9 \\
\bottomrule
\end{tabular*}
\end{table}